# Extended Ligand π-Conjugation Enables Strong Interlayer Electronic Coupling in Two-Dimensional Metal–Organic Frameworks

Yunlong Fan[1,‡], Haoyang Zhang[1,‡], Zhenghan Zhang[2], Jinkun Guo[1], Haolin Zhong[1], Yingchao Wang[3,4], Tianyang Chen[5], Ze-Fan Yao[6], Lei Sun[3,4], Jian Li[2] and Jin-Hu Dou[1*]

[1]National Key Laboratory of Advanced Micro and Nano Manufacture Technology; Key Laboratory of Polymer Chemistry and Physics of Ministry of Education, School of Materials Science and Engineering, Peking University, Beijing, 100871, China.

[2]School of Chemistry and Chemical Engineering, Nanjing University, Nanjing, 210093, China.

[3]Department of Chemistry and Department of Physics, School of Science and Research Center for Industries of the Future, Westlake University, 600 Dunyu Road, Hangzhou, Zhejiang Province, 310030, China.

[4]Institute of Natural Sciences, Westlake Institute for Advanced Study, 18 Shilongshan Road, Hangzhou, Zhejiang Province, 310024, China.

[5]Guangdong Basic Research Center of Excellence for Aggregate Science, School of Science and Engineering, The Chinese University of Hong Kong (Shenzhen), Shenzhen, Guangdong, 518172, China.

[6]Beijing National Laboratory for Molecular Sciences (BNLMS), Key Laboratory of Polymer Chemistry and Physics of Ministry of Education, Center of Soft Matter Science and Engineering, College of Chemistry and Molecular Engineering, Peking University, Beijing 100871, China.

‡These authors contribute equally.

*Correspondence: doujinhu@pku.edu.cn (J. D.)

**ABSTRACT:** Charge transport along the stacking direction of layered materials is critical for the development of vertical electronic devices. However, achieving efficient interlayer charge transport through molecular design remains a significant challenge. Here, we show that extending the π-conjugated framework of organic ligands provides an effective way for enhancing interlayer electronic coupling and promoting out-of-plane charge transport in two-dimensional conductive metal–organic frameworks (2D c-MOFs), a class of emerging van der Waals materials. The extended π-conjugated framework strengthens interlayer electronic coupling, facilitating charge transport along the stacking direction. Band structure calculations and single-crystal electrical measurements reveal intrinsic metallic electronic characteristics and transport behavior in the high-temperature regime, respectively, with an out-of-plane conductivity of 295 S/cm, the highest reported for 2D c-MOFs to date and exceeding that of most 2D materials. This work establishes ligand π-conjugation extension as a molecular design strategy for enhancing interlayer electronic coupling and achieving efficient out-of-plane charge transport in layered materials.

## Introduction

Two-dimensional materials can be stacked through van der Waals interactions to form high-quality heterostructures for vertical devices[1-5]. However, the pronounced bonding anisotropy of most layered materials often limits orbital overlap across van der Waals gaps, thereby weakening interlayer electronic coupling and impeding out-of-plane charge transport[6-7]. Graphite, for example, exhibits highly anisotropic charge transport, with conductivity within its π-conjugated layers far exceeding that along the stacking direction[8]. Therefore, a central challenge is to simultaneously modulate interlayer interactions and electronic coupling through chemical design while retaining the advantages of noncovalent interlayer connectivity and assembly, thereby improving out-of-plane charge transport and advancing the development of vertical electronic materials.

Two-dimensional conductive metal–organic frameworks (2D c-MOFs), assembled from conjugated organic ligands and metal ions, combine tunable topologies, porosity and intrinsic electrical conductivity, attracting broad interest in both fundamental research and applications[9-21]. Although through-space interactions between adjacent π–d-conjugated layers provide an important pathway for out-of-plane charge transport[22], weak interlayer electronic coupling can limit transport efficiency. Reported conductivities of 2D c-MOFs are typically below 1 S/cm[23-28], comparable to the out-of-plane conductivities of many other 2D materials[29-31]. Molecular design strategies for strengthening this interlayer coupling and thereby enhancing intrinsic charge transport remain poorly explored.

Insights from organic electronics suggest that extending fused aromatic backbones can enhance intermolecular electronic coupling in π-conjugated materials[32-33]. In 2D c-MOFs, coordination-induced charge transfer and ligand oxidation provide a means of modulating carrier concentrations, while extending the π-conjugated ligand backbone can promote electronic delocalization and interlayer coupling, potentially facilitating out-of-plane charge transport. Hence, we employed tribenzo[f,k,m]tetraphen-2,3,6,7,11,12,15,16-octaol (TBA) featuring an extended fused aromatic backbone, as a linker to construct a 2D c-MOFs. Single-crystal structural analysis reveals that Cu–O coordination links the TBA ligands into a porous two-dimensional conjugated network. Notably, $Cu_2TBA$ single crystal exhibits a crossover from metallic-like to semiconducting-like transport behavior near 266 K, yields a room-temperature electrical conductivity up to 295 S/cm, exceeding the corresponding value for most 2D materials.

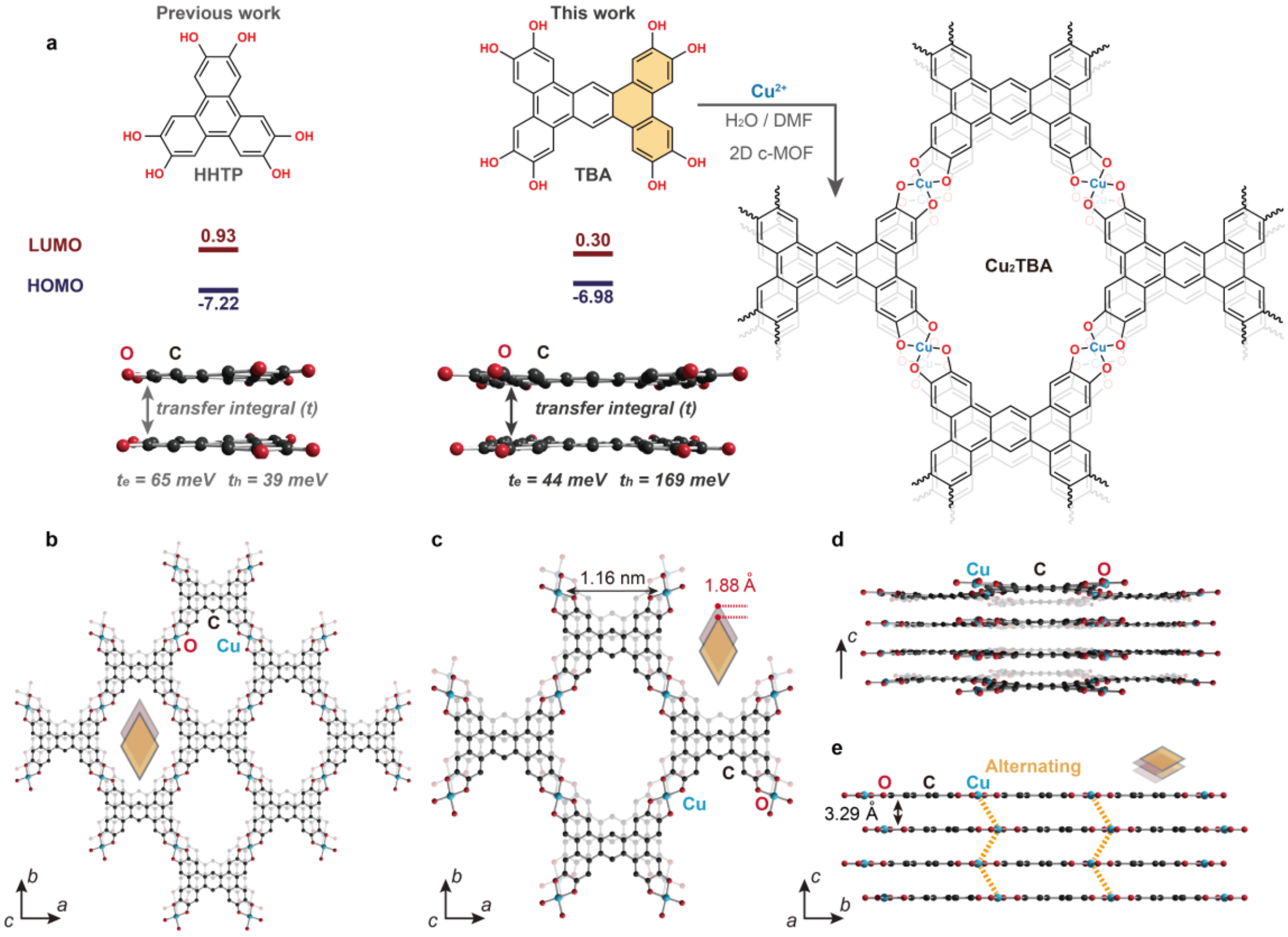

**Figure 1.** (a) Chemical structures, energy levels and transfer integral of HHTP and TBA. Right panel: schematic for the synthesis of $Cu_2TBA$. (b)–(e) Single-crystal structures of $Cu_2TBA$ viewed along different directions.

## Results and Discussion

### Synthesis and characterization

The effect of π-conjugation extension on the electronic structures of the ligands was elucidated by DFT calculations, which demonstrate the frontier orbital energy levels and electrostatic potential distributions of hexahydroxytriphenylene (HHTP), and TBA (Figure 1a). As the fused aromatic backbone expands from HHTP to TBA, the ligands exhibit progressively higher isotropic and anisotropic polarizabilities, narrower HOMO–LUMO gaps, and more negative dimer binding energies (Figure 1a, Table S1). Meanwhile, the electrostatic potential maps reveal changes in the spatial distribution of electrostatic potential upon π-conjugation extension, which may influence intermolecular electrostatic interactions (Figure S2). More importantly, the TBA dimer exhibits a substantially larger intermolecular transfer integral than the HHTP dimer (Figure 1a), indicating that extending the ligand π-conjugated system can significantly enhance intermolecular electronic coupling and facilitate charge transfer (Figure 1a). Collectively, these findings provide molecular-level insights into the potential role of extended π-conjugation in modulating interlayer interactions and electronic structures[22, 34].

To further investigate the influence of the molecular structure of ligands within the framework on charge transport, we selected $Cu^{2+}$ as the metal node to construct $Cu_2TBA$. $Cu^{2+}$ readily adopts a square-planar coordination geometry with catecholate-based ligands, providing a suitable metal center for the construction of a 2D framework with a well-defined coordination configuration. Accordingly, $Cu_2TBA$ was synthesized under hydrothermal conditions. The TBA ligand features an extended fused aromatic π-conjugated core decorated with multiple hydroxyl groups that serve as coordination sites, which may enhance charge delocalization. However, its large aromatic backbone and limited hydration capacity result in poor solubility in water. Consequently, TBA predominantly remains dispersed in suspension at the initial stage of the reaction. Upon addition of $Cu^{2+}$, the reaction suspension gradually changes color, suggesting the occurrence of metal–ligand coordination between $Cu^{2+}$ and TBA, which promotes subsequent framework assembly. The powder X-ray diffraction pattern reveals well-crystallized nature of $Cu_2TBA$ sample (Figure S5). Optical and scanning electron microscope reveal rod-shaped crystals, with lengths exceeding 10 μm (Figures S6-7). Furthermore, the selected-area electron diffraction pattern displays well-defined diffraction spots, providing further evidence of the high structural order of the crystals along stacking direction (Figure S4).

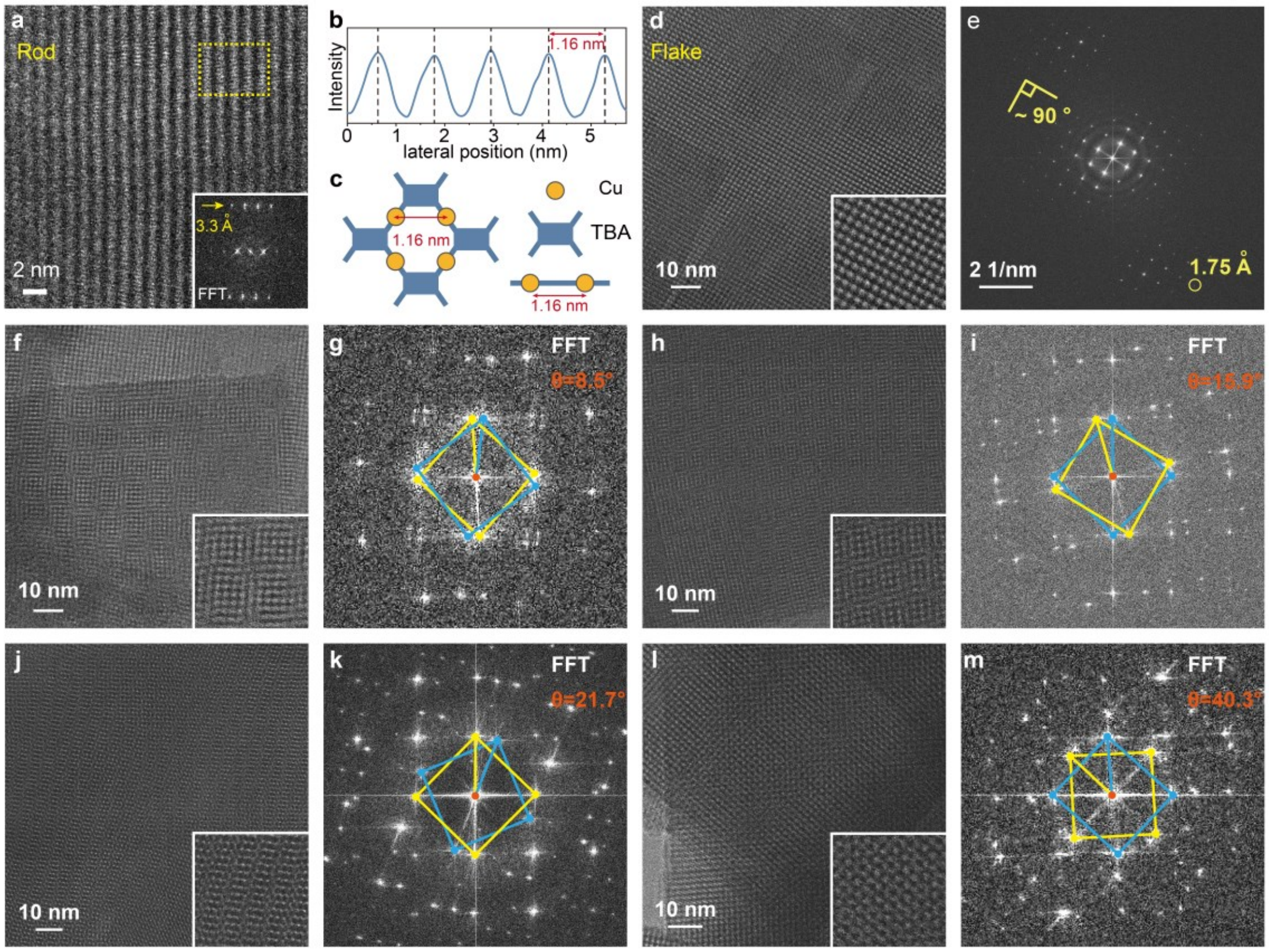

**Figure 2.** (a) Cryogenic electron microscopy (cryo-EM) characterization of $Cu_2TBA$ rod. Inset: FFT image. (b) Average intensity in the *c* direction along ab plane from the yellow dashed region. (c) Schematic illustration for imaging direction of (a). (d) cryo-EM image of $Cu_2TBA$ flake. (e) FFT image of (d). (f)-(m) HRTEM images of stacked $Cu_2TBA$ flake with varied twisted angles and corresponding FFT.

The high crystallinity of $Cu_2TBA$ enabled atomic structure determination by microcrystal electron diffraction (micro-ED, Figure S8). $Cu_2TBA$ consists of TBA ligands interconnected by $[CuO_4]$ secondary building units (SBUs), which form extended two-dimensional π-conjugated sheets with rhombic pores approximately 1.6 nm in size. These atomically thin layers stack via van der Waals interactions with an interlayer spacing of 3.29 Å. Adjacent layers adopt an alternating slipped stacking arrangement with a lateral displacement of 1.88 Å along the b axis.

High-resolution transmission electron microscope (HRTEM) of the rod provided a direct real-space view of this layered order. Well-resolved, periodically spaced lattice fringes extend throughout the imaged region, evidencing the high structural order (Figure 2a). Notably, the lattice fringes directly reveal a well-stacked nature of $Cu_2TBA$. Meanwhile, the corresponding fast Fourier transform (FFT) contains sharp, discrete diffraction spots and a characteristic spacing of approximately 3.3 Å, in good consistent with single-crystal structural analysis. A line-intensity profile extracted from the region marked by the yellow dashed line displays a periodic modulation with a distance of 1.16 nm, agreeing well with the adjacent Cu-Cu repeat distance along *a* direction (Figures 2b, c).

Structural analysis of the rod-shaped crystals reveals ordered interlayer stacking of $Cu_2TBA$ along the crystallographic *c* axis, whereas the flake-like crystals provide complementary insights into its in-plane lattice arrangement. The flake-like $Cu_2TBA$ crystals exhibit a nearly square morphology (Figure S9). HRTEM images reveal lattice periodicities of approximately 1.6 nm along in-plane directions, with an included angle of approximately 90°, indicating a nearly square periodic arrangement in projection (Figure 2d, Figures S10-12). The corresponding FFT exhibits well-defined discrete diffraction spots, with high resolution up to 1.75 Å.

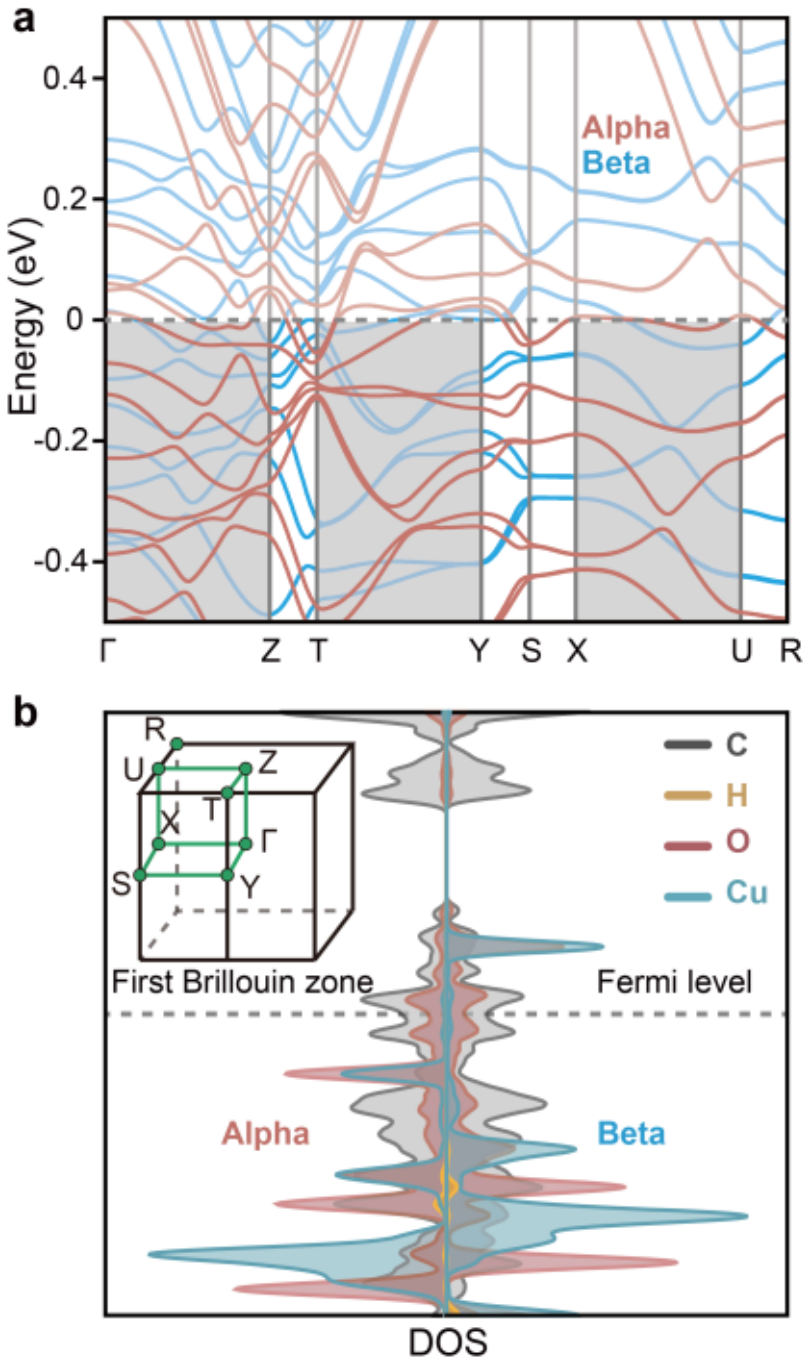

**Figure 3.** Spin-polarized band structure calculation for (a) alpha and beta-spin channels based on density functional theory $Cu_2TBA$. (b) Atom-projected density of states of $Cu_2TBA$. Inset: corresponding first Brillouin zone and high-symmetry points.

Notably, partial overlap of $Cu_2TBA$ flakes, potentially occurring during crystal growth or subsequent sample preparation, gives rise to interfaces with different relative orientations (Figure S13). HRTEM images reveal pronounced periodic lattice-contrast modulations in the overlapping regions (Figures 2f, h, j, and l). The corresponding FFT patterns display two sets of diffraction patterns (Figures 2g, i, k, and m). Analysis of the angular offsets between the two sets of diffraction spots yields interflake twist angles of approximately 8.5°, 15.9°, 21.7°, and 40.3°, respectively. These rotational misalignments produce spatially varying local registry between the stacked periodic lattices, giving rise to long-wavelength moiré modulations in framework. This additional structural degree of freedom provides a method to modulate the in-plane moiré superlattice periodicity in 2D c-MOFs and offers opportunities to explore its potential influence on interfacial charge transport.

By performing spin-polarized density functional theory (DFT) calculations based on single-crystal structure of $Cu_2TBA$, we investigated how the extended π system of TBA contributes to interlayer charge transport. Multiple bands in both the alpha- and beta-spin channels cross the Fermi level ($E_F$) with pronounced dispersion along Γ–Z, the van der Waals stacking direction, indicating a metallic electronic structure and enhanced interlayer electronic coupling in the ideal crystal (Figure 3a). The asymmetry between the two spin channels may arise from exchange interactions involving the Cu 3d orbitals[35-36].

The spin-resolved density of states (DOS) of $Cu_2TBA$ is non-zero at the Fermi level, consistent with a metallic electronic structure (Figure 3b). The atom-projected DOS shows that states near $E_F$ derive predominantly from the C and O atoms from the TBA ligands within the framework. This ligand character, together with the pronounced band dispersion along the out-of-plane direction, suggests that enhanced coupling between the extended π systems of TBA ligands in adjacent layers promotes charge delocalization along the stacking direction, providing a microscopic basis for the predicted out-of-plane metallic transport.

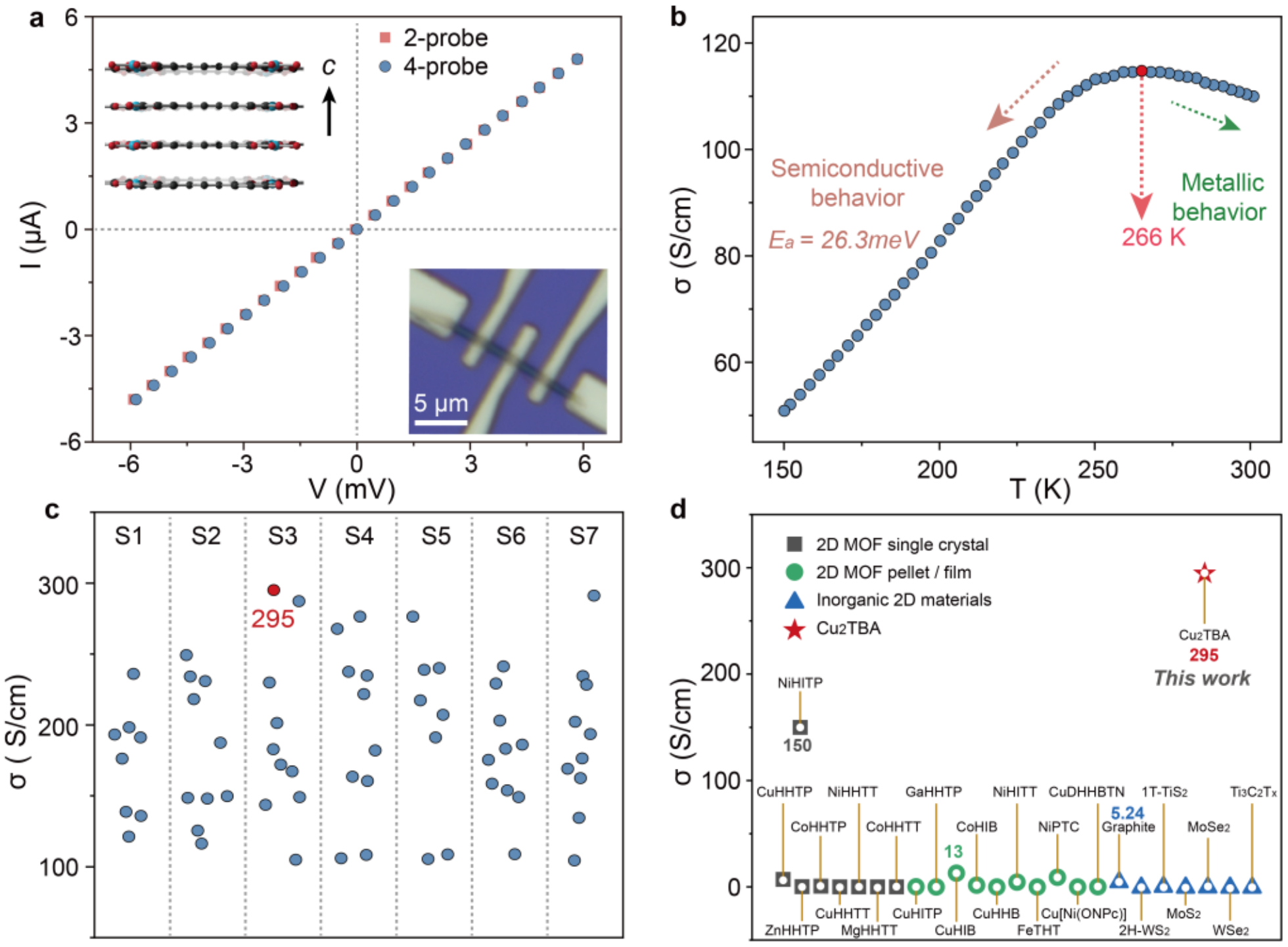

**Figure 4.** (a) Room-temperature two-probe and four-probe electrical measurement of $Cu_2TBA$ single crystal. Inset: optical microscope image of fabricated single-crystal device and schematic for electrical measurement direction. (b) Variable temperature-dependent electrical measurement of $Cu_2TBA$ single crystal. (c) Statistics of $Cu_2TBA$ single crystal electrical

conductivity with different device batches (S1 to S7). (d) Conductivity statistics for representative 2D MOFs and out-of-plane conductivity statistics for representative inorganic 2D materials.

High-quality $Cu_2TBA$ single crystals enable direct probing of intrinsic interlayer charge transport in the extended π-conjugated framework (Figure 4a, Figure S17). At room temperature, both two- and four-probe measurements exhibit linear current–voltage characteristics, with nearly identical responses (Figure 4a), indicating negligible contact resistance and validating the suitability of the crystals for probing their intrinsic charge transport properties.

Variable-temperature conductivity measurements reveal an unusual transport crossover in $Cu_2TBA$ (Figure 4b). Above 266 K, the conductivity decreases with increasing temperature, displaying a metallic-like temperature dependence. The metallic-to-semiconducting transport crossover observed in $Cu_2TBA$ at approximately 266 K may be associated with temperature-dependent changes in interlayer stacking, which could weaken electronic coupling between adjacent TBA ligands and reduce charge delocalization along the stacking direction. In the temperature range of 150–266 K, $Cu_2TBA$ exhibits semiconducting behavior, with the out-of-plane conductivity decreasing upon further cooling. The natural logarithm of the out-of-plane conductivity shows a linear dependence on the inverse temperature (Figure S20), indicating an Arrhenius-type thermally activated transport process with 26.3 meV activation energy.

Notably, $Cu_2TBA$ single crystals exhibit exceptional charge transport capability along the stacking direction, reaching a room-temperature conductivity of up to 295 S/cm (Figure 4c, Figures S18-20, Table S3). This value exceeds the out-of-plane conductivities reported for most two-dimensional materials (Figure 4d), highlighting the potential of extended π-conjugated ligands to enhance interlayer electronic coupling and overcome the intrinsic limitation imposed by weak van der Waals gap. Consistently high conductivities across multiple batches of single-crystal devices support the reproducibility and intrinsic nature of interlayer transport (Figure 4c). The exceptionally high and reproducible out-of-plane conductivity, together with the ligand-derived electronic states near the Fermi level and pronounced Γ–Z band dispersion revealed by DFT calculations, provides compelling evidence for efficient interlayer charge delocalization. These results demonstrate that extending ligand π-conjugation represents an effective strategy for enhancing interlayer electronic coupling and promoting charge transport along the van der Waals stacking direction.

## Conclusion

In summary, this work demonstrates that extending the π-conjugated framework of organic ligands is an effective strategy to enhance interlayer electronic coupling and charge transport along the van der Waals stacking direction. By employing the extended π-conjugated ligand, $Cu_2TBA$ single crystals exhibit an exceptionally high out-of-plane conductivity of up to 295 S/cm, exceeding the values reported for most two-dimensional materials. Electronic structure calculations further reveal that the states near the Fermi level are predominantly ligand-derived, accompanied by pronounced band dispersion along the stacking direction, highlighting the critical role of interlayer ligand coupling in charge transport. Furthermore, temperature-dependent conductivity measurements reveal intrinsic metallic-like transport behavior above 266 K. Together, our work demonstrates the importance of extended π-conjugation in promoting interlayer electronic coupling, and provides a molecular design strategy for overcoming the limitations of weak van der Waals interfaces toward efficient out-of-plane charge transport in layered materials.

## ASSOCIATED CONTENT

### Supporting Information

The following files are available free of charge.
Complete experimental procedures and other supporting data. (PDF)
The crystallographic information has been deposited in the Cambridge Crystallographic Data Centre (CCDC) under accession codes 2608988 for $Cu_2TBA$.

## AUTHOR INFORMATION

### Corresponding Author

*Jin-Hu Dou

doujinhu@pku.edu.cn (J. D.)

### Author Contributions

†Y.F. and H. Z. contributed equally to this work.

### Funding Sources

This work was financially supported by the National Natural Science Foundation of China (Grant No. 22171185, 22575005).

### Notes

The authors declare no competing interests.

## ACKNOWLEDGMENT

The staff at beamlines BL14B of the National Facility for Protein Science in Shanghai (NFPS) at the Shanghai Synchrotron Radiation Facility (SSRF) are acknowledged for the assistance of powder X-ray diffraction data collection. Cryo-EM was performed at Electron Microscopy Laboratory of Peking University with the assistance of Xuemei Li. We appreciate the Molecular Materials and Nanofabrication Laboratory (MMNL) in the College of Chemistry and Electron Microscopy Laboratory of Peking University for the support of instruments to perform device fabrication and characterization. We sincerely appreciate the High-Performance Computing Platform of Peking University for supporting the computational work.

## REFERENCES

1. Geim, A. K.; Grigorieva, I. V., Van der Waals heterostructures. *Nature* **2013,** *499*, 419-425.
2. Wan, Z.; Qian, Q.; Huang, Y.; Duan, X., Layered hybrid superlattices as designable quantum solids. *Nature* **2024,** *635*, 49-60.
3. Zhou, J.; Ren, H.; Huang, Y.; Duan, X., Modular synthesis of chemically programmable superlattices. *Nat. Mater.* **2026,** *25*, 1306-1320.
4. Georgiou, T.; Jalil, R.; Belle, B. D.; Britnell, L.; Gorbachev, R. V.; Morozov, S. V.; Kim, Y.-J.; Gholinia, A.; Haigh, S. J.; Makarovsky, O.; Eaves, L.; Ponomarenko, L. A.; Geim, A. K.; Novoselov, K. S.; Mishchenko, A., Vertical field-effect transistor based on graphene–WS2 heterostructures for flexible and transparent electronics. *Nat. Nanotechnol.* **2013,** *8* , 100-103.

5. Britnell, L.; Gorbachev, R. V.; Jalil, R.; Belle, B. D.; Schedin, F.; Mishchenko, A.; Georgiou, T.; Katsnelson, M. I.; Eaves, L.; Morozov, S. V.; Peres, N. M. R.; Leist, J.; Geim, A. K.; Novoselov, K. S.; Ponomarenko, L. A., Field-Effect Tunneling Transistor Based on Vertical Graphene Heterostructures. *Science* **2012,** *335*, 947-950.

6. Barré, E.; Dandu, M.; Kundu, S.; Sood, A.; da Jornada, F. H.; Raja, A., Engineering interlayer hybridization in van der Waals bilayers. *Nat. Rev. Mater.* **2024,** *9*, 499-508.

7. Siao, M. D.; Shen, W. C.; Chen, R. S.; Chang, Z. W.; Shih, M. C.; Chiu, Y. P.; Cheng, C. M., Two-dimensional electronic transport and surface electron accumulation in $MoS_2$. *Nat. Commun.* **2018,** *9*, 1442.

8. Ambrosi, A.; Chua, C. K.; Bonanni, A.; Pumera, M., Electrochemistry of Graphene and Related Materials. *Chem. Rev.* **2014,** *114*, 7150-7188.

9. Zhang, X.; He, T.; Liu, Y.; Dai, X.; Liu, G.; Chen, C.; Wu, W.; Zhu, J.; Yang, S. A., Magnetic Real Chern Insulator in 2D Metal–Organic Frameworks. *Nano Lett.* **2023,** *23*, 7358-7363.

10. Misumi, Y.; Yamaguchi, A.; Zhang, Z.; Matsushita, T.; Wada, N.; Tsuchiizu, M.; Awaga, K., Quantum Spin Liquid State in a Two-Dimensional Semiconductive Metal–Organic Framework. *J. Am. Chem. Soc.* **2020,** *142*, 16513-16517.

11. Wang, Z. F.; Su, N.; Liu, F., Prediction of a Two-Dimensional Organic Topological Insulator. *Nano Lett.* **2013,** *13* (6), 2842-2845.

12. Campbell, M. G.; Liu, S. F.; Swager, T. M.; Dincă, M., Chemiresistive Sensor Arrays from Conductive 2D Metal–Organic Frameworks. *J. Am. Chem. Soc.* **2015,** *137*, 13780-13783.

13. Campbell, M. G.; Sheberla, D.; Liu, S. F.; Swager, T. M.; Dincă, M., $Cu_3(hexaiminotriphenylene)_2$: An Electrically Conductive 2D Metal–Organic Framework for Chemiresistive Sensing. *Angew. Chem. Int. Ed.* **2015,** *54*, 4349-4352.

14. Sheberla, D.; Bachman, J. C.; Elias, J. S.; Sun, C.-J.; Shao-Horn, Y.; Dincă, M., Conductive MOF electrodes for stable supercapacitors with high areal capacitance. *Nat. Mater.* **2016,** *16*, 220-224.

15. Wu, G.; Huang, J.; Zang, Y.; He, J.; Xu, G., Porous Field-Effect Transistors Based on a Semiconductive Metal–Organic Framework. *J. Am. Chem. Soc.* **2016,** *139*, 1360-1363.

16. Yao, M.-S.; Lv, X.-J.; Fu, Z.-H.; Li, W.-H.; Deng, W.-H.; Wu, G.-D.; Xu, G., Layer-by-Layer Assembled Conductive Metal-Organic Framework Nanofilms for Room-Temperature Chemiresistive Sensing. *Angew. Chem. Int. Ed.* **2017,** *56*, 16510-16514.

17. Zhao, R.; Liang, Z.; Zou, R.; Xu, Q., Metal-Organic Frameworks for Batteries. *Joule* **2018,** *2* (11), 2235-2259.

18. Park, G.; Lee, G.; Kim, K.; Park, S. S., Sequential $Zn^{2+}$-$H^+$ storage in a 2D conductive metal-organic framework for advanced aqueous zinc-ion battery. *Chem* **2026**, 103129.

19. Lee, H.; Lee, H. J.; Choe, M.; Park, J.; Yi, Y.; Im, S.; Park, S. H.; Choi, H. C.; Park, J. H.; Park, S. S., Lithography-Compatible Conductive Metal–Organic Frameworks for Scalable Electronics. *Adv. Mater.* **2026,** *38*, e75003.

20. Park, G.; Hendon, C. H.; Park, S. S., Geometry-Dependent Linker Spin States and Real-Space Band Topology in Two-Dimensional Conductive Metal–Organic Frameworks. *ACS Mater. Lett.* **2026,** *8*, 2171-2177.

21. Park, G.; Moon, S.; Yi, J.; Hendon, C. H.; Park, S. S., Homoconjugation-Enabled Kagome Bands in a Layer-Decoupled Two-Dimensional Conductive Triptycene-Based Metal–Organic Framework. *J. Am. Chem. Soc.* **2026,** *148*, 16090-16098.

22. Xie, L. S.; Skorupskii, G.; Dincă, M., Electrically Conductive Metal–Organic Frameworks. *Chem. Rev.* **2020,** *120*, 8536-8580.

23. Dou, J.-H.; Arguilla, M. Q.; Luo, Y.; Li, J.; Zhang, W.; Sun, L.; Mancuso, J. L.; Yang, L.; Chen, T.; Parent, L. R.; Skorupskii, G.; Libretto, N. J.; Sun, C.; Yang, M. C.; Dip, P. V.; Brignole, E. J.; Miller, J. T.; Kong, J.; Hendon, C. H.; Sun, J.; Dincă, M., Atomically precise single-crystal structures of electrically conducting 2D metal–organic frameworks. *Nat. Mater.* **2020,** *20*, 222-228.

24. Meng, Z.; Jones, C. G.; Farid, S.; Khan, I. U.; Nelson, H. M.; Mirica, K. A., Unraveling the Electrical and Magnetic Properties of Layered Conductive Metal-Organic Framework With Atomic Precision. *Angew. Chem. Int. Ed.* **2022,** *61*, e202113569.

25. Hmadeh, M.; Lu, Z.; Liu, Z.; Gándara, F.; Furukawa, H.; Wan, S.; Augustyn, V.; Chang, R.; Liao, L.; Zhou, F.; Perre, E.; Ozolins, V.; Suenaga, K.; Duan, X.; Dunn, B.; Yamamto, Y.; Terasaki, O.; Yaghi, O. M., New Porous Crystals of Extended Metal-Catecholates. *Chem. Mater.* **2012,** *24*, 3511-3513.

26. Meng, Z.; Aykanat, A.; Mirica, K. A., Welding Metallophthalocyanines into Bimetallic Molecular Meshes for Ultrasensitive, Low-Power Chemiresistive Detection of Gases. *J. Am. Chem. Soc.* **2019,** *141*, 2046-2053.

27. Yang, M.; Zhang, Y.; Zhu, R.; Tan, J.; Liu, J.; Zhang, W.; Zhou, M.; Meng, Z., Two-Dimensional Conjugated Metal–Organic Frameworks with a Ring-in-Ring Topology and High Electrical Conductance. *Angew. Chem. Int. Ed.* **2024,** *63*, e202405333.

28. Sporrer, L.; Zhou, G.; Wang, M.; Balos, V.; Revuelta, S.; Jastrzembski, K.; Löffler, M.; Petkov, P.; Heine, T.; Kuc, A.; Cánovas, E.; Huang, Z.; Feng, X.; Dong, R., Near IR Bandgap Semiconducting 2D Conjugated Metal-Organic Framework with Rhombic Lattice and High Mobility. *Angew. Chem. Int. Ed.* **2023,** *62*, e202300186.

29. Vijayan, G.; Uzhansky, M.; Koren, E., Spreading resistance and conductance anisotropy in multilayer $MoS_2$. *Appl. Phys. Lett.* **2024,** *124*, 133101.

30. Faisal, M. A.; Zhang, P., Impact of Anisotropic Conductivity on Current Crowding and Spreading Resistance in Vertical Contacts to 2D Thin Films. *ACS Appl. Electron. Mater.* **2026,** *8*, 854-864.

31. Takegami, K.; Hatakeyama, K.; Tsugawa, T.; Tomatsu, S.; Yuji, A.; Sakuda, Y.; Ida, S., Intrinsic Proton Conduction in Metallic Ti3C2Tx MXene Membranes Revealed by Direct-Current Decoupling. *J. Am. Chem. Soc.* **2026,** *148*, 33474-33485.

32. Coropceanu, V.; Cornil, J.; da Silva Filho, D. A.; Olivier, Y.; Silbey, R.; Brédas, J.-L., Charge Transport in Organic Semiconductors. *Chem. Rev.* **2007,** *107*, 926-952.

33. Fratini, S.; Nikolka, M.; Salleo, A.; Schweicher, G.; Sirringhaus, H., Charge transport in high-mobility conjugated polymers and molecular semiconductors. *Nat. Mater.* **2020,** *19*, 491-502.

34. Wang, M.; Dong, R.; Feng, X., Two-dimensional conjugated metal–organic frameworks (2D c-MOFs): chemistry and function for MOFtronics. *Chem. Soc. Rev.* **2021,** *50*, 2764-2793.

35. Pratt, F. L.; López-Alcalá, D.; Garcia-Lopez, V.; Clemente-León, M.; Baldoví, J. J.; Coronado, E., Properties of the frustrated spin 1/2 kagome material $Cu_3(HOTP)_2$. *Phys. Rev. Res.* **2025,** *7*, 023007.

36. Yang, L.; He, X.; Dincă, M., Triphenylene-Bridged Trinuclear Complexes of Cu: Models for Spin Interactions in Two-Dimensional Electrically Conductive Metal–Organic Frameworks. *J. Am. Chem. Soc.* **2019,** *141*, 10475-10480.

## SYNOPSIS TOC

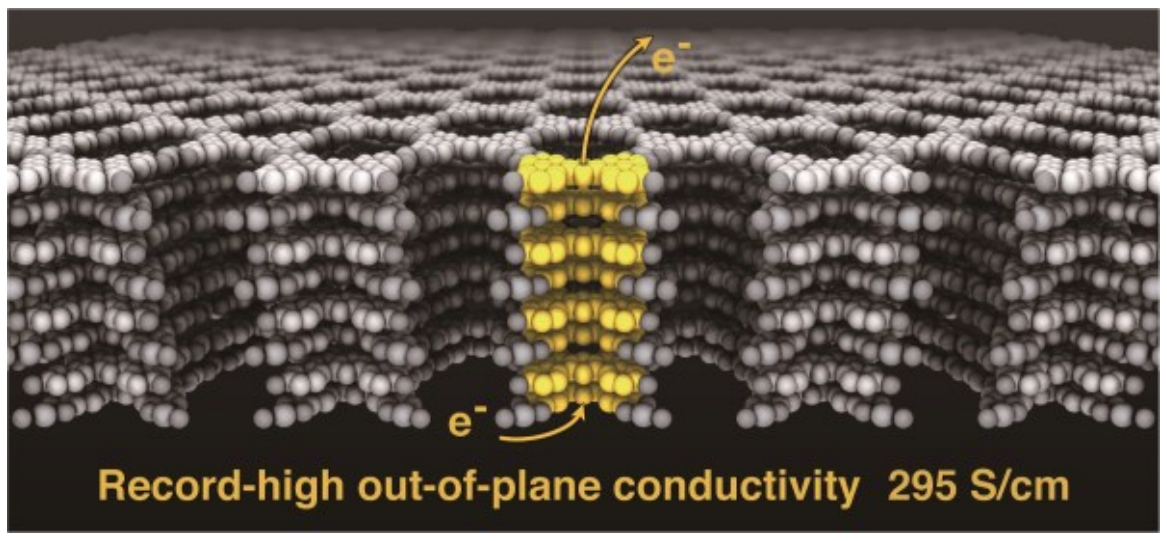